# Unveiling the Semiconducting Nature in [Fe, Co, Ni, Cu]-Triphenylenehexathiol Metal-Organic Frameworks

*Marco Ballabio*[#], Ilias M. Oikonomou[#], Alejandro Núñez López, Samuel Mañas-Valero, Miroslav Položij, Cristina Navío, Thomas Heine*, Eugenio Coronado* & Enrique Cánovas**

Marco Ballabio, Cristina Navío, Enrique Cánovas: IMDEA Nanociencia, Campus Universitario de Cantoblanco, Faraday 9, 28049 Madrid, Spain

Ilias M. Oikonomou, Miroslav Polozij, Thomas Heine: Chair of Theoretical Chemistry, Faculty of Chemistry and Food Chemistry, TU Dresden, Dresden, Germany

Miroslav Položij, Thomas Heine: Centrum for Advanced Systems Understanding (CASUS), Görlitz, Germany

Miroslav Položij, Thomas Heine: Helmholtz-Zentrum Dresden-Rossendorf (HZDR), Dresden, Germany

Thomas Heine: Department of Chemistry, Yonsei University and IBS Center for Nanomedicine, Seoul, Republic of Korea

Alejandro Núñez López, Samuel Mañas-Valero, Eugenio Coronado: Instituto de Ciencia Molecular (ICMol), Universitat de València, Catedrático José Beltrán 2, Paterna, 46980 Spain

[#] Contributed equally: Marco Ballabio, Ilias M. Oikonomou

* Corresponding authors: Marco Ballabio, Thomas Heine, Eugenio Coronado, Enrique Cánovas

## Abstract

Although most metal–organic frameworks (MOFs) are electrical insulators, the emergence of few examples of electrically conductive ones, such as the so-called graphene analogue MOFs, has established a promising class of active materials for energy-related technologies. However, the fundamental electronic properties of conductive MOFs remain controversial, with ostensibly identical materials reported as either semiconductors or metals. Here we report a comprehensive study that brings both experimental evidence and computational support to elucidate the relationship between the presence of a bandgap and the metal cation nature and valency for four transition metal triphenylenehexathiol-based MOFs. A multi-tool approach that includes THz spectroscopy, electrical contact method, X-ray photoelectron spectroscopy and *ab initio* density functional theory simulations consistently identifies semiconducting behavior across all the samples and underscore the significance of mixed oxidation states in further enhancing the electronic and charge-transport properties of MOFs. These findings reconcile previous discrepancies in the literature and establish a unified picture of charge transport in this family of conductive MOFs.

## Introduction

Metal-organic frameworks (MOFs) constitute a class of hybrid coordination polymers consisting of metal ions or clusters connected by organic ligands. The intrinsic crystalline structure and tunable porosity of these structures, that can provide an extraordinary surface area per unit volume, has resulted in a natural appeal to use MOFs in capture, storage, and controlled release of molecules, making them highly promising candidates for applications in the environmental, energy, and biomedical fields.[1] However, most MOFs developed to date are electrical insulators. Only recently, electrically conductive MOFs (c-MOFs) have been realized and hence we have begun to explore yet other broad areas of potential applications as active and passive elements in optoelectronics, chemiresistive sensing, photo- and electro-catalysis and energy storage.[2–4]

Among the reported c-MOFs, the so called 2D graphene analogues currently display record conductivities and charge carrier mobilities.[5–7] These materials are often based on triphenylene linkers, where the polycyclic aromatic hydrocarbon can be terminated with different substituents, typically -OH, -$NH_2$ or –SH, in order to form a chemical bond with the desired metallic cation (e.g. M = Fe, Co, Ni, Cu).[8,9] The triphenylene building blocks guide the arrangement of the MOFs in a planar fashion with hexagonal symmetry that display hexagonal pores with ~2 nm in diameter. These 2D layers form naturally 3D van der Waals stacks following $\pi$-$\pi$ interactions. The high conductivity reported for these samples has often been linked to maximization of $\pi$-$\pi$ interlayer interactions boosting charge delocalization along the out-of-plane direction, as well as conjugated $\pi$-$d$ bonds contributing to in-plane charge transport.[2,10,11]

Critically for the field development, reports on 2D c-MOFs still show disparities on very fundamental aspects like the presence of an energy gap, i.e. whether the samples are metallic or semiconducting for ostensibly chemically identical materials.[12] The prevailing view in the community is that these discrepancies could mainly arise from differences in crystallinity and microstructure (polycrystalline, defect-rich powders in contrast to highly ordered films or single crystals),[13] variations in layer stacking or orientation,[11] and differing levels of defects, vacancies, and mixed valence[14] that might modify carrier concentration and also band structure. The presence of intentional and unintentional guest molecules, activation and processing history, as well as measurement geometry and contact quality (pellets vs thin films vs single crystals, in-plane vs cross-plane) further influence the reported semiconducting vs metallic nature, as well as the eventual transport mechanism displayed by the samples (*e.g.* band-like or hopping). As a result, recent works emphasize that most 2D c-MOFs are intrinsically metallic,[15,16] but other evidence shows that they can approach or display a more appealing semiconducting behavior under certain circumstances,[13] making detailed reports of synthesis, activation, structural characterization, and transport protocols essential for meaningful comparison of literature data.[17]

In this work, we investigate a broad family of M-THT (THT = 2,3,6,7,10,11-triphenylenehexathiol) 2D MOFs, prepared with four different transition metal cations (Fe, Co, Ni and Cu), applying a combined experimental and computational approach to establish a relationship between the metal cation and material electronic properties; specifically, we focus our attention on the presence or absence of an energy gap and the nature of charge transport for this c-MOF sub-family. To fulfil these tasks, we employ a set of experimental techniques, including valence band X-ray photoelectron spectroscopy (VB-XPS), contact-based 4-probe method and contactless optical pump-THz probe spectroscopy (OPTP). According to the results derived from all these techniques, every sample presented in this work shows semiconductor properties and signatures of band-like charge transport independently of the metal center employed in the structure. More in detail, VB-XPS shows for most of the samples the absence of occupied states in proximity of the Fermi level which is a fingerprint of semiconductors, with Ni-THT alone revealing likely a more metallic character; 4-probe conductivity measurements show for every sample an activation energy which could be consistent with the presence of a bandgap; the semiconducting nature for the samples is confirmed by a positive photoconductivity obtained from OPTP. Ab initio density functional theory (DFT) calculations support these findings by showing that materials with +2 oxidation states are always metals, due to the large dispersive bands out-of-plane, whereas +3 (+1 for Cu) tend to be semiconductors, except $Ni^{3+}$. The perspective shifts when we examine the electronic properties of mixed oxidation states ($Fe^{2+/3+}$) based on XPS data. In this case, we observe a semiconducting behavior defined by a narrow bandgap of ~0.22 eV, along with more dispersive bands compared to the $Fe^{3+}$ model. These findings align with experimental results and underscore the significance of mixed oxidation states in determining the electronic and charge-transport properties of THT-based MOFs.

## Samples characterization

For the synthesis of the four types of $M_3(THT)_2$ (M = Fe, Co, Ni and Cu) MOFs (**Figure 1a**), we employed the so called liquid-liquid interface method as described in Huang et al. (see SI for the details).[18] The product of the synthetic route is a thin film that is deposited on a UV-grade fused silica substrate; these films were covered with a spin-coated layer of polystyrene in order to prevent oxidation of the samples. Furthermore, the films were kept in a nitrogen filled glove box and taken out only for the different measurements. The samples that were coated and stored like just described didn’t show signs of degradation and gave reproducible photoconductivity signals for more than two years. Infrared and Raman spectroscopies provide clear evidence of metal-ligand coordination and rule out the presence of uncoordinated ligand in the samples (SI). First, we analyzed the crystallinity and crystal structure of the samples. As an exemplary case, electron microscopy analysis of $Fe_3(THT)_2$ is shown in **Figure 1b.** The characterization reveals that the sample is defined by crystalline regions with domain sizes in the range of tens of nanometers. $Co_3(THT)_2$ also shows nanometer-sized crystalline domains with a hexagonal order that are put in evidence in the Fourier Transform of the XRD data (see SI) while $Ni_3(THT)_2$ and $Cu_3(THT)_2$ present a more amorphous character, in line with the broadness of monitored the XRD peaks, as discussed below.

Elemental analysis with X-ray photoelectron spectroscopy (XPS) performed on samples that were not protected by the polystyrene capping is shown in **Figure 1c**. From the data we observe the oxidation state of the different metal centers in the samples. With the exception of the Fe-based MOF, every metal center is present in the 2+ state, coherently with the precursor salt that has been used in their synthesis. Nevertheless, in the case of $Fe_3(THT)_2$, we can assign the peaks around 710 and 725 eV to the coexistence of mixed Fe(II)/Fe(III) oxidation states already in the as-prepared material despite starting with a pure Fe(II) precursor. The analysis of the XPS spectra in Figure 1c estimates a ratio 70:30 between Fe(III):Fe(II). In this case, to presumably preserve the charge neutrality of the compound, the Fe(III) requires the presence of a $Na^+$ counter ion left over from the mother solution. XRD data and the DFT energy optimization of the crystalline structure of $Fe_3(THT)_2$ reveals a slightly tilted AA stacking of the 2D polymer layers, *i.e.* with Fe atoms sitting almost on top of each other (**Figure 1d**). [7] Additionally, when left in air unprotected, in these $M_3(THT)_2$ MOFs the metal-sulfur bond is prone to oxidation to various degree depending on the chemical identity. This is particularly evident in the case of the iron-sulfur bond described by the features around 162 eV (see SI).

In order to explore the semiconducting or metallic nature of the samples, we looked at the valence band edge of the XPS data (VB-XPS, **Figure 1e**). The samples display for $Co_3(THT)_2$, $Cu_3(THT)_2$ and $Fe_3(THT)_2$ a response that is consistent with a p-type semiconductor, with no occupied electron states at the Fermi energy ($E_F$). Only the case of Ni is more ambiguous and could be interpreted as metal or heavily doped semiconductor, since we observe some electrons with energy correspondent to $E_F$ reaching the XPS detector.

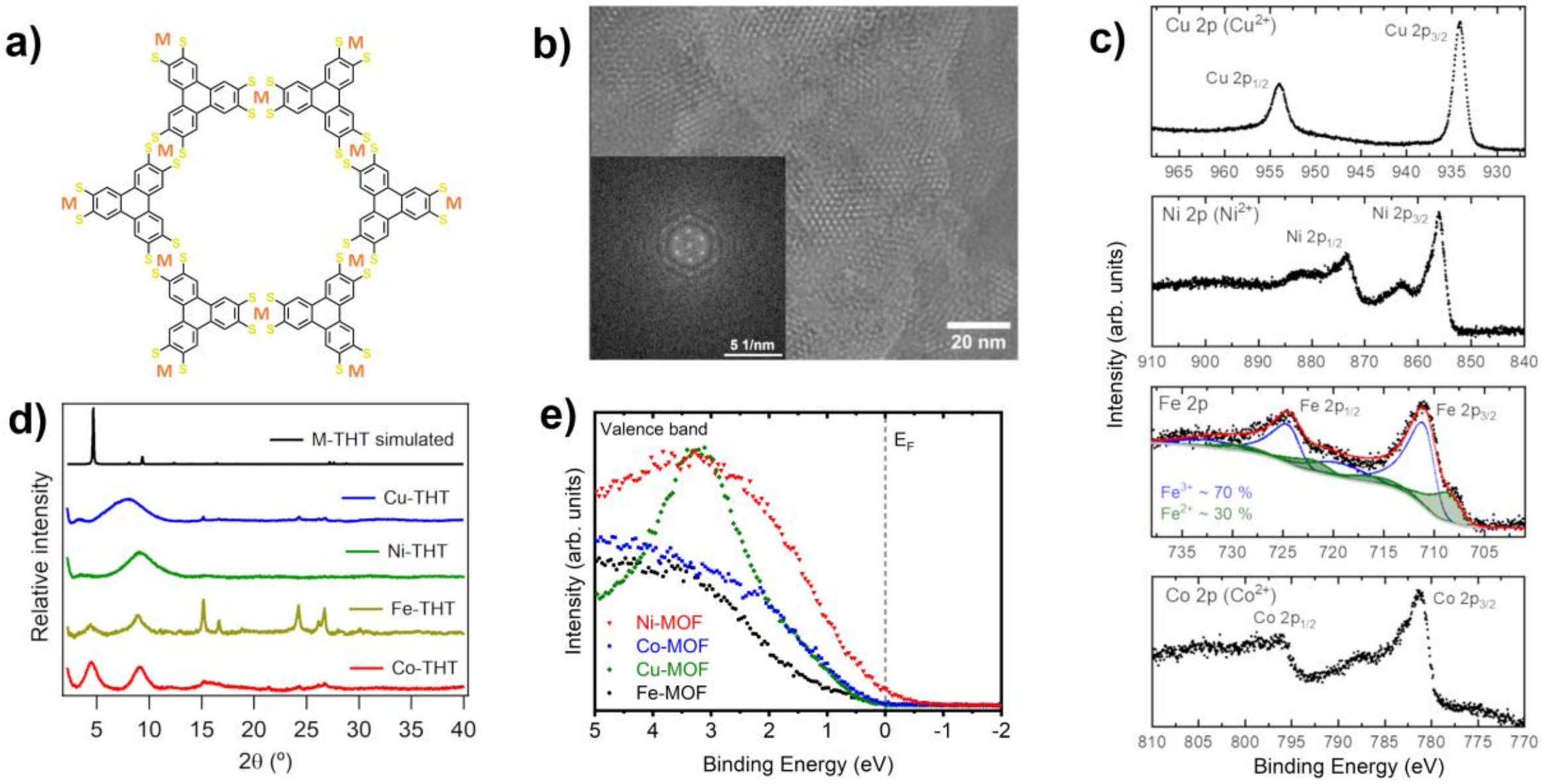

*Figure 1. a) Graphical rendering of the structure of a $M_3(THT)_2$ MOF. b) High-resolution STEM images of $Fe_3(THT)_2$ and its Fourier transform (inset). c) XPS spectra of the metal center region for each MOF. d) Calculated and experimental powder XRD spectra of the M-THT MOFs. e) XPS spectra of the valence band region of the MOFs.*

## DC conductivity in THT-based MOFs

In **Figure 2** we report electrical contact measurement of the films conducted via the 4-probe method. We perform IV curves as a function of temperature and, by fitting in the ohmic region, we obtain the resistance. At room temperature, the IV curves show a linear behavior (except for the Cu derivative; see Supplementary Section S4) and the conductivity of the films was measured to be 1.6, 0.02, 1.9 and 0.7 S/m for Co, Cu, Fe and Ni derivatives, respectively. These values fall in the range of the reported literature for similar conductive MOFs.[6] While cooling down, the IV curves start exhibiting a sigmoidal behavior until they become highly insulating. Every measurement shows a temperature-activated conductivity that can be modelled by an Arrhenius function. The fit delivers activation energies of $179.3 \pm 0.7$, $352 \pm 13$, $200.2 \pm 0.6$ and $340.1 \pm 1.5$ meV for Co, Cu, Fe and Ni derivatives, respectively. The origin of these activation energies could be related for instance with defect states within the forbidden band, but also with direct thermal activation of charge carriers across a narrow

IR gap. This last option is supported by our previous reports on $Fe_3(THT)_2$ MOFs,[7,19], where the activation energy was unambiguously linked to a narrow gap, where the estimated activation energies corresponded to half of the Arrhenius activation energy.[7,19] If this case for the M-THT family, the 4-probe experiment could describe the behavior of a semiconductor in the intrinsic region, *i.e.* when the thermal energy is able to excite directly electrons from the valence band to the conduction band.

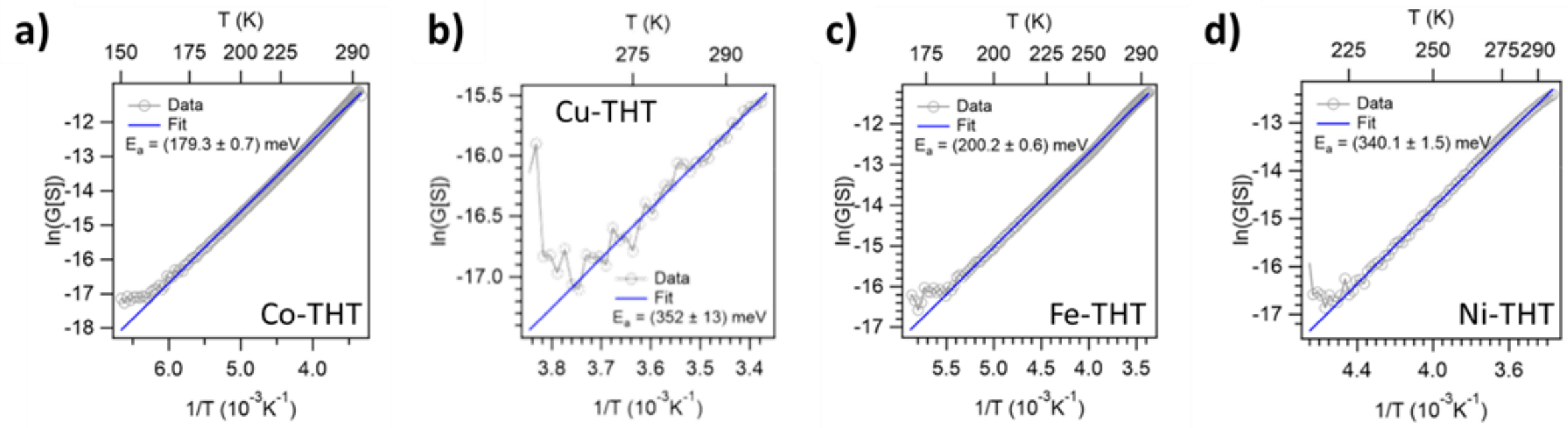

*Figure 2. Arrhenius plot of the 4-probe conductivity of the $M_3(THT)_2$ MOFs analyzed in this work.*

## AC conductivity in THT-based MOFs

To further interrogate the semiconducting or metallic nature of the samples as well as the charge transport mechanism, we performed Optical Pump-THz Probe spectroscopy (OPTP).[7,20,21] In **Figure 3** we plot the THz photoconductivity as a function of the pump-probe delay. For every sample, we observe a fast sub-ps increase of photoconductivity after the arrival of the pump, which decays in about a picosecond. After this rapid decay, a smaller long-lived component is apparent for all the samples, which is a signature of gapped materials and mimics the one observed previously in $Fe_3(THT)_2(NH_4)_3$ semiconducting samples displaying band-like charge transport.[7] Furthermore, and importantly, the sign of the optically induced THz modulation is already very informative about the semiconducting or metallic nature of the samples. A positive signal like the one resolved for the samples corresponds to the generation of conductive species after the absorption of the light pulse, which is typical of semiconductors. For metals, on the other hand, the main effect of a light pulse impinging on the material is the heating of the free electron plasma, resulting in increased sample resistance and therefore a negative transient conductivity that usually lasts a few picoseconds.[22–25] In our set of samples, we can observe that all the samples have a THz photoconductivity between 7 and 17 S/m under our illumination conditions (68 $mJ/cm^2$). The differences in photoconductivity reflect the capability of each MOF to convert an incoming photon into a free electron. In other words, the photoconductivity is proportional to the product of the MOF absorption coefficient and the photon-to-electron conversion quantum yield. The dynamics presented here have a striking similarity, which might suggest that the metal centers do not have a prominent effect on the transient photoconductivity, which in turn will be rather dominated by the organic linkers, the polycrystalline morphology of the samples or by an inherent property of this MOF lattice structure.

Once the semiconducting nature of the samples has been revealed by the monitored OPTP dynamics (consistent with DC probes and VB-XPS data), we analyze in more depth the mechanism of charge transport in the samples by analyzing the frequency-resolved complex conductivity of the signals in our THz spectral window (between 0.5 and 2.1 THz). We collect the transient waveform at about 0.5 ps after photoexcitation, where the transient is at its maximum value (Figure 3). The obtained data for all the samples, independently of the metal center nature, reveal a frequency resolved conductivity which is consistent with the presence of free charge carriers in samples that experience some degree of charge localization. As such we adjust the data to the Drude-Smith model, which is widely used to phenomenologically describe deviation from the classical free-carrier conductivity in the presence of mesoscopic scattering events like those occurring at grain boundaries, in line with polycrystalline nature of samples (see Fig 1b and SI).[26] The Drude-Smith model takes the form of:

$$\sigma_{DS}(\omega) = \frac{\omega_p^2 \varepsilon_0 \tau_s}{1 - i\omega\tau_s} \cdot \left(1 + \frac{c}{1 - i\omega\tau_s}\right) \qquad (1)$$

where $\omega_p$, $\varepsilon_0$, $\tau_s$ stand for plasma frequency, vacuum permittivity and scattering time, respectively. The term $c \in [-1,0]$ represents the so-called carrier backscattering factor and takes the extreme values of 0 in the case of fully free charges, thus recovering the original Drude model, and -1 when the particle is tightly bound.

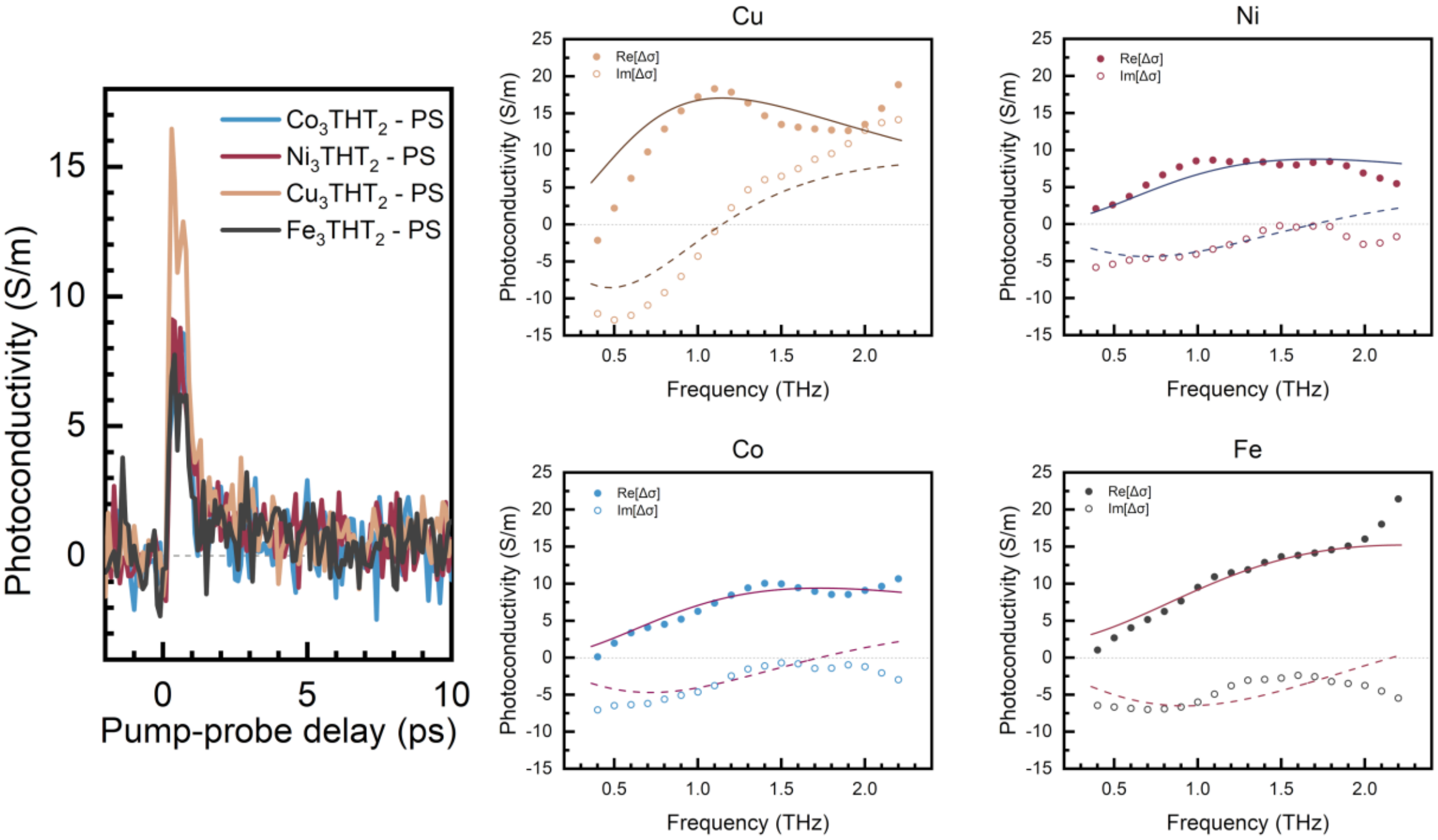

*Figure 3. On the left panel, the transient photoconductivity as a function of the pump-probe delay of various $M_3(THT)_2$ MOF upon photoexcitation with an 800nm laser pulse. The four right panels show the frequency-resolved photoconductivities of the M-THT at the peak of the transient photoconductivity. Solid (dashed) lines are the fits of the real (imaginary) component.*

The results of the fits are reported in **Table 1.** Every sample shows a c parameter either very close to or equal to -1, which, according to the model, means that charge transport is almost completely suppressed in all the samples in the DC limit, independently of the chemical identity of the metal center. This is often expected for polycrystalline samples, where grain boundaries might impede long-range charge transport. The values for the scattering time listed in Table 1 are comparable, even if not in a strict quantitative way, to the ones that were reported for $Fe_3(THT)_2(NH_4)$.[7]

*Table 1. Summary of the Drude-Smith parameters from the fits of the peak photoconductivity showed in Figure 3.*

| $\boldsymbol{M_3(THT)_2}$ | $\boldsymbol{\omega_p}$ **(rad·THz)** | $\boldsymbol{\tau_s}$ **(fs)** | **c** |
| --- | --- | --- | --- |
| **Co** | $(1.54 \pm 0.02) \cdot 10^4$ | $92 \pm 2$ | $-1 \pm 0.01$ |
| **Cu** | $(1.44 \pm 0.02) \cdot 10^4$ | $139 \pm 4$ | $-1 \pm 0.03$ |
| **Fe** | $(1.92 \pm 0.02) \cdot 10^4$ | $69 \pm 1$ | $-0.94 \pm 0.01$ |
| **Ni** | $(1.14 \pm 0.02) \cdot 10^4$ | $94 \pm 2$ | $-1 \pm 0.02$ |

Joining the results of valence-band edge XPS, 4-probe measurement and THz spectroscopy we can confidently state that all the samples analyzed here are semiconductors likely with a bandgap in the f-IR region. however, whether this is an inherent property of the samples or rather a consequence of the specificity of the samples is unknown at present. For instance, we cannot rule out that this observation is the result of a gap opening by the high degree of disorder that might characterize these MOFs, as suggested by Foster et al. in the similar case of $Ni_3(HITP)_2$.[27] Another hypothesis, bolstered by Sun *et al.* especially for the case of Fe based MOFs,[14] is that mixed valence states of the MOF metal centers are responsible for both higher steady state conductivity and lower activation energy. Inspired by these findings, we performed DFT calculations in order to explore if different oxidation and spin states of the metal centers in layered M-THT MOFs can be responsible for the semiconducting nature for the analyzed samples.

## Ab initio calculations

Given the debate about the intrinsic properties of the M-THT MOF family, we aim to understand the conditions these materials can undergo a gap opening and shed more light on the nature of the charge transport. To this end, we calculate the electronic properties of the $M_3(THT)_2$ MOFs using the DFT method, with respect to both oxidation state and spin state of the metal atoms. For all four metal centers (M = Fe, Co, Ni, Cu), we consider both the standard +2 oxidation state, as a-priory expected by the metal salt precursor that has been used to prepare the samples, as well as +3 (+1 for the Cu-THT) with the addition of a counter ion, namely $Na^+$ (Table S1), to account for a possible oxidation of the material. Both oxidation states can be observed in the experimental systems, as can be seen in the XPS results displayed in Figure 1c. The calculated structures of $M^{2+}$-THT and $M^{3+}$-THT show flat to wavy configurations, depending on the metal (**Figure 4**, Supplementary Figure S9). Importantly, we observe a very strong interaction between the 2D-MOF layers, which in bulk behave almost like a 3D material with weak bonds between the metal and sulfur atoms from adjacent layers.

A plethora of different spin states were examined to find out the most stable configuration for each metal center and oxidation state (Supplementary Table S1). Figure 4 illustrates the electronic structure of the most stable configurations for each M-THT. MOFs with +2 oxidation state are all metallic with a strong directional anisotropy; in-plane they behave as very narrow-gap semiconductors, but out of plane they are metals with strong band dispersion. In comparison, for $Co^{3+}$, $Fe^{3+,}$ and $Cu^+$, we observe semiconducting behavior, with varying band gaps (1.9 eV, 1.92 eV, and 0.72 eV, respectively) and band morphology indicating large effective masses. $Ni^{3+}$ MOF deviates from this trend, with a band structure similar to that for the $Ni^{2+}$ system. These properties can be attributed to the chemical environment in THT-MOFs. In +2 oxidation states, the strong interaction between layers leads to bond formation between metals and sulfur from adjacent layers. This leads to out-of-plane conductive ribbons, which are responsible for the out-of-plane conductivity calculated from DFT calculations. Similar behavior has already been reported for a different class of layered c-MOF, particularly LnHTTP (Ln = La, Nd, Ho, Yb), which also forms similar out-of-plane connections and also exhibits the combination of in-plane semiconductivity and out-of-plane metallicity.[28] In contrast, the presence of $Na^+$ counterions disrupt this interaction, leading to semiconducting behavior in all metals except Ni.

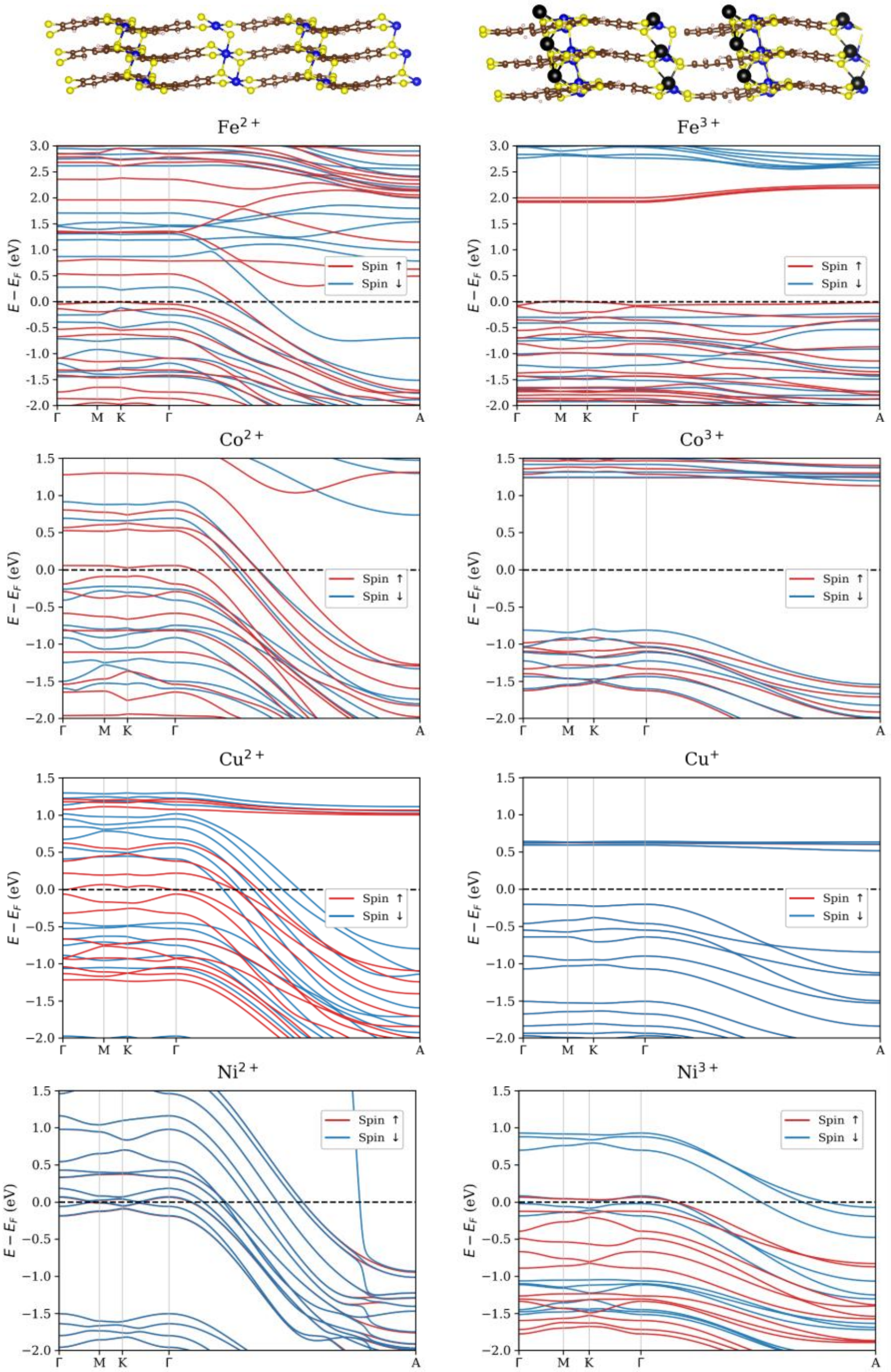

*Figure 4. Atomistic models of $Fe_3(THT)_2$ MOFs with different +2 (left) and +3 (right) oxidation states. Black spheres represent $Na^+$ counterions counterbalancing the charge in Fe(+3)-THT. The*

*electronic properties of Fe (+2/+3), Co (+2/+3), Ni (+2/+3), and Cu (+2/+1) (THT)-based MOFs were calculated using DFT calculations with the PBE0/POB-TZVP level of theory.*

It is worth noting that for $Ni^{3+}$-THT, we have also found a metastable high-spin configuration, which exhibits half-metallic behavior, without the need for chirality or the presence of defects,[29,30] with one spin channel being metallic and the other semiconducting with a bandgap equal to 0.34 eV (Supplementary Figure S10). Half-metals are desirable for applications as spin filters in quantum computing, and our prediction highlights the potential of organic crystals in quantum applications.[31,32] However, the experimental stabilization of high-spin states remains an open challenge that warrants further investigation.

In experimental conditions, as it is revealed in our XPS analysis and particularly in the case of Fe (Figure 1c and S3), MOFs often exhibit non-uniform structures with mixed valence states.[33] Similar mixed states are under-investigated in the literature due to high structural complexity. Indicatively, we simulated a mixed oxidation state of $Fe^{2+/3+}$ to understand its effect in THT MOFs. To properly treat the atomistic model, despite the limitations of the small unit cell needed for precise band structure calculations, we distribute the $Na^+$ ions evenly throughout the unit cell, with half of the atoms in the +2 oxidation state and the other half in the +3 oxidation state, distributed so that the structure does not contain pure $Fe^{2+}$ or pure $Fe^{3+}$ chains in the out-of-plane direction (**Figure 5a and 5b**). The band structure of our $Fe^{2+/3+}$-THT model differs significantly from both pure-state materials, being a narrow bandgap material with a gap of 0.22 eV (**Figure 5c**). Beyond its semiconducting character, the enhanced band dispersion suggests smaller carrier effective masses, highlighting the potential for efficient band-like charge transport.

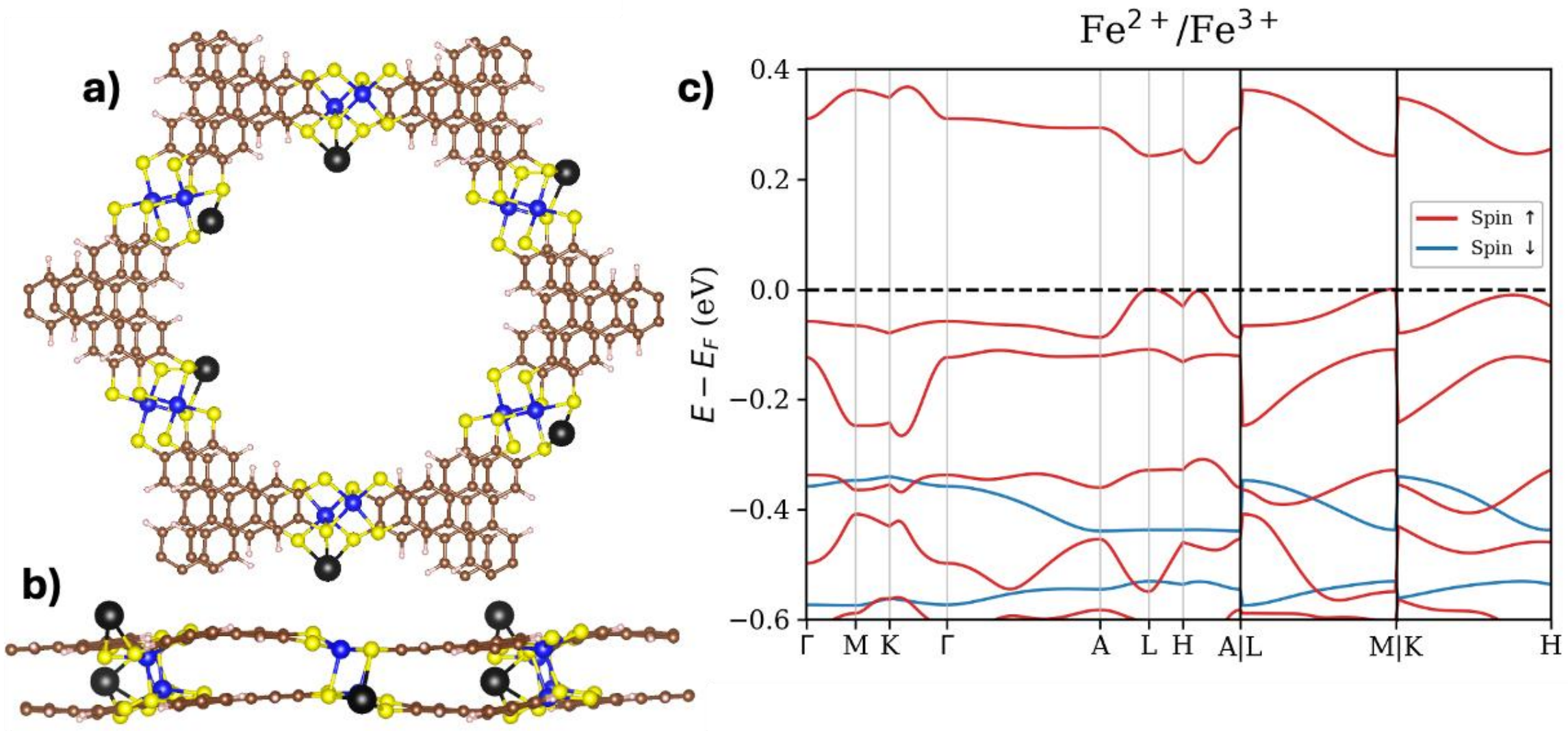

*Figure 5. Top (a) and side (b) views of $Fe_3(THT)_2$ MOF with mixed oxidation states ($Fe^{2+/3+}$). Electronic properties calculated with PBE0/POB-TZVP are illustrated in (c), indicating a narrow bandgap semiconducting property with larger dispersive bands, which imply the presence of band-like charge transport.*

In light of the results of DFT analysis, we can reconcile all the experimental evidence provided by VB-XPS, 4-probe and OPTP by affirming that in the presence of mixed-valence ions, most of the M-THT MOFs can acquire a narrow-gap semiconductor character. Together with the gap narrowing, the bands become more dispersive, suggesting a path for lower effective mass and therefore higher mobility and conductivity. The case of $Ni_3(THT)_2$ is unique among the tested samples in the sense that VB-XPS and simulations are in contrast with both conductivity studies with 4-probe and OPTP; more work is needed to understand better these discrepancies.

## Conclusions

Graphene analogues 2D MOFs are among the most promising porous materials that display good charge transport properties. Thanks to the complementary information provided by elemental analysis, electrical contact measurements and Optical Pump-THz Probe spectroscopy, we were able to demonstrate the semiconducting properties of four distinct samples of metal-triphenylenehexathiolate MOFs. Different oxidation states can control energy gap opening and transport properties, resulting in semiconducting or metal character for this THT-based MOF sub-family. However, the presence of mixed oxidation states in real samples can result in a narrow bandgap semiconducting behavior, as demonstrated on a mixed $Fe^{2+}/Fe^{3+}$-THT, with larger dispersive bands in comparison to the semiconducting $Fe^{3+}$, indicating lower effective masses for free charge carriers and promoting signatures of band-like charge transport.

## Methods

### *Optical Pump-THz Probe Spectroscopy*

Optical Pump-THz Probe Spectroscopy (OPTP) is a contact-free, completely optical method capable of measuring the mechanisms of charge transport in a given sample by providing the complex-valued photoconductivity in the THz region, which is a frequency band (1 THz = 4 meV) in between the domains of what traditionally we refer as optics, *i.e.* the high frequency portion of the electromagnetic spectrum, and electronics, the low frequency one.[34,35] In our THz spectrometer, a Ti:sapphire amplified laser system (Spitfire ACE, Spectra-Physics) that emits pulses of about 65 fs duration and 800 nm at a 1 kHz repetition rate is used to drive both the optical pump and the THz probe lines. About 1.2 W of the total output is used to power up the spectrometer and the vast majority is available for the optical excitation. A fraction of the main beam of approximately 100 mW is used for THz generation and detection. THz radiation is generated by optical rectification in a ZnTe crystal ($\langle 110 \rangle$ orientation, 0.5 mm thickness, Eksma Optics), illuminated with a collimated beam of 800 nm light. This configuration is capable of generate THz radiation between 0.3 and 3 THz. The emitted THz light is first collimated and subsequently focused on the sample using a pair of off-axis parabolic mirrors. The transmitted THz pulse is then collected and focused onto a second, identical ZnTe crystal by another pair of parabolic mirrors, where the instantaneous THz field strength is detected through electro-optical sampling.

We photo-excite the sample with a total energy of 260 µJ per pulse (spot diameter = 1.1 mm FWHM, 274 $\mu J/mm^2$). After the arrival of the pump beam, a THz probe pulse propagates through the sample in a non-invasive way. In the case of a thin film, the differential THz transmission $\frac{\Delta T}{T}$ is linked to the photoconductivity $\Delta\sigma$ according to the formula:[20,36]

$$\Delta\sigma = -\frac{(n_1+n_2)}{Z_0 d}\frac{\Delta T}{T} \tag{M1}$$

Where $n_i$ indicates the refractive index of the media before (air, $n_1 = 1$ ) and after ($SiO_2$, $n_2 = 1.9$) the thin film of thickness $d$, while $Z_0$ stands for the vacuum impedance. The thickness of the films was measured via profilometry to be 6.3 ± 2.6 µm for Ni-THT, 7.4 ± 3.0 µm for Fe-THT, 7.8 ± 4.5 µm for Cu-THT and 10.7 ± 4.3 µm for Co-THT.

### *Ab initio calculations*

All the calculations were performed with the Crystal23 DFT code.[37] MOFs’ geometries were optimized using the PBE functional augmented with D3 dispersion correction,[38,39] including spin polarization. Geometry optimizations were performed on a 3 × 3 × 6 Monkhorst–Pack grid. Tight convergence thresholds (0.0015/0.0010 for maximum/RMS gradients and atomic displacements) were used for $Fe^{2+}$, $Ni^{2+}$, $Cu^{2+}$, and $Fe^{3+}$ systems, whereas relaxed thresholds (0.0150/0.0100) were adopted for $Co^{2+}$, $Ni^{3+}$, $Co^{3+}$, and $Cu^{+}$. Electronic properties for the individual oxidation states were calculated with the hybrid PBE0 functional in a 3 × 3 × 6 grid.[40] For the mixed oxidation states ($Fe^{2+/3+}$) due to the size and complexity of the structure, geometry optimization was performed using PBE+D3 and relaxed convergence criteria (0.0150/0.0100), in a 1 × 1 × 2 k-point grid; the electronic properties were then calculated using PBE0 in a 7 x 7 x 14 grid. In all calculations, POB-TZVP basis set was used.

### *X-Ray Photoelectron Spectroscopy*

X-ray photoelectron spectroscopy (XPS) measurements were performed using a monochromatic Al-ka as excitation source (1486.7 eV). The ejected electrons were collected in a hemispherical electron analyzer (SPHERA U7), using a pass energy of 20 eV to have a resolution of 0.6 eV. A flood gun (Specs FG-500) was used to compensate the built-up charge (3 eV, 40 mA) The binding energy reference is taken in C 1s centered at 284.5 eV.

## Data Availability Statement

The data that support the findings of this study are openly available in NOMAD at 10.17172/nomad.hdvh-1fx5 and at IMDEA Nanoscience institutional repository at https://hdl.handle.net/20.500.12614/4303.

## Acknowledgements

The Spanish authors acknowledge financial support from the the Spanish Ministerio de Ciencia, Innovación y Universidades (MICIU) (“Severo Ochoa” and “María de Maeztu” Grants for Centers and Units of Excellence (refs. CEX2020-001039S and CEX2024-001467-M cofinanced by FEDER). M.B. thanks the funding received from the grant JDC2022-048249-I, funded by MICIU/AEI/10.13039/501100011033 and by the “European Union NextGenerationEU/PRTR E. Canovas acknowledges funding from MICIU - AEI Spanish Projects CNS2022-136203 Consolidación investigadora, and CPP2025-012668, Proyectos Colaboración Público Privada. E. Coronado, SMV and ANL thanks financial support from the MICIU (Project 2D-SPICE, ref. PID2023-149309OB-I00) and the Generalitat Valenciana (PROMETEO Program, CIPROM/2024/51). SMV thanks the Spanish MICIU for the Ramón y Cajal program RYC2024-048264-I. IMO, MP and TH acknowledge financial support from Deutsche Forschungsgemeinschaft projects, Collaborative Research Center 1415 (Chemistry of Synthetic 2D Materials) and Priority Program SPP 2244 (2D Materials-Physics of van der Waals [Hetero]structures).